\documentclass[11pt]{article}
\usepackage[margin=1in]{geometry}
\usepackage{amsmath,amssymb}
\usepackage{booktabs}
\usepackage{graphicx}
\usepackage{listings}
\usepackage{xcolor}
\usepackage[hidelinks]{hyperref}
\usepackage{enumitem}

\title{CGIO: Coexistence of CPU- and GPU-Initiated I/O\\
on a Single NVMe Namespace}
\author{Lei Tian \quad Wenhao Gu$^{*}$\\
       National University of Defense Technology\\
       {\tt \{tianlei01, guwenhao16\}@nudt.edu.cn}\\
       $^{*}$Corresponding author.}

\begin{document}
\maketitle

\begin{abstract}
GPU applications increasingly bypass the host kernel and issue NVMe I/O
directly from GPU memory, while host applications on the same machine keep
using the kernel NVMe stack. One namespace, two full initiators, two I/O
stacks: this configuration is already common, yet no system defines its
semantics. Left uncoordinated, it fails silently. On a production NVMe-oF
target we quantify three failure classes of the uncoordinated configuration:
every read served from the kernel page cache during GPU ownership is stale
(100\% of $10^5$ sampled reads); NVMe Write-Exclusive reservations cause
the device to silently reject non-sovereign writes (2.65M rejections in
60\,s, unreported to applications); and concurrent writers reduce device
state to a non-deterministic last-writer-wins. This paper defines
\emph{dual-sovereignty coexistence} — at any instant exactly one initiator
holds write sovereignty, sovereignty migrates at application-phase
granularity, and every non-sovereign access fails as an explicit protocol
event — and presents CGIO, three orthogonal mechanisms that enforce it on
unmodified NVMe hardware: a reservation write gate with a closed-loop
re-registration protocol, a five-phase handover whose drains are real
(fsync-before-acknowledge), and a dual-source version gate that invalidates
the kernel page cache. A complete prototype requiring no target changes and
no fast-path checks achieves 275 sovereignty handovers with zero failures
at 0.88--1.44\,ms median, drains of at most 1.65\,ms, front-end write
latency of at most 57\,$\mu$s across switches on both stacks, fail-slow
takeover in 2.53\,s, host read applications sustaining 133K IOPS
(218\,$\mu$s p99) while sovereignty alternates, and a phase-alternating
workload that moves +12.1\% more data than either fixed path by switching
sovereignty per phase; and GPU-direct checkpointing in a live GPT-2 124M
training run is 7.8$\times$ faster than \texttt{torch.save}, dropping the
host from 93\% to under 1\% of a core.
\end{abstract}

\section{Introduction}
Modern GPU applications increasingly bypass the host kernel and issue NVMe
I/O directly from GPU memory. BaM places NVMe queue pairs inside the GPU and
pulls data on demand from flash~\cite{bam}; GPUfs exposes a file-system
interface to GPU threads~\cite{gpufs}; GNStor drives remote all-flash
arrays over RDMA from GPU memory with user-managed queues~\cite{gnstor};
training jobs checkpoint multi-GB model state straight out of GPU memory. On
the same machine, host applications --- a RocksDB instance serving point
lookups, a training dataloader reading shards --- continue to use the kernel
NVMe stack, with page-cache semantics, file systems, and the host I/O
ecosystem built on top of them. One namespace, two full initiators, two I/O
stacks: this configuration already appears in GPU storage benchmarks and
ad-hoc pipelines, yet no system defines its semantics.

Left uncoordinated, the configuration fails as silent data corruption rather
than as errors. On a production NVMe-oF target with a kernel initiator and a
GPU initiator operating on the same namespace, we quantify three failure
classes. Without write gating, GPU writes issued while the kernel initiator
holds ownership are rejected by the device's NVMe Write-Exclusive (WE)
reservation with no error surfaced to the application: 2.65 million silent
rejections in sixty seconds. Without cache coherence, every read served from
the kernel page cache during GPU ownership is stale: 100\% of 100{,}039
sampled reads. Without ownership handover, two writers interleave on the
same blocks and the final device state is a non-deterministic
last-writer-wins. None of these failures is reported by any component; they all silently
change the data the application sees. Nor is the traditional checkpoint
path free of cost: on our testbed, a GPT-2 124M training run checkpoints
1.03\,GB of GPU-resident state via \texttt{torch.save}, and each
checkpoint freezes training for 1.9\,s while the host serializes tensors
and drives the write --- whereas the GPU-sovereign path completes the
same checkpoint in 0.24\,s with the host contributing 11\,ms of CPU
(\S\ref{sec:eval-checkpoint}).

This paper asks what it takes for a CPU and a GPU to be full peers on one
NVMe namespace: at any instant exactly one side holds \emph{write
sovereignty}; sovereignty migrates between them at application-phase
granularity in under a millisecond; every access by the non-sovereign side
either fails as an explicit protocol event or reads a provably current view;
and the data-plane fast path carries no locks, tables, or coherence checks.
The sovereignty abstraction lets mixed CPU/GPU workloads pick the I/O path
that matches each phase --- host semantics when an application needs them,
GPU-direct when it needs those --- instead of committing to one stack per
volume. Agentic LLM workloads are a natural fit: GPU-side inference and
CPU-side tool execution alternate in producing and consuming task state
that must be persisted on shared storage.

Realizing this semantics on unmodified NVMe hardware raises three
challenges. First, mutual exclusion must be enforced by the device, but NVMe
reservation commands are whitelisted only on I/O queues of our target,
reservation state is keyed by initiator identity, and each preemption
invalidates the losing side's registration, so every handover needs a
closed-loop re-registration protocol driven through the data path itself.
Second, handover must be seamless in the presence of kernel buffered writes:
at multi-GB/s dirty rates, \texttt{pwrite} calls stall inside writeback
throttling for seconds, and dirty pages that reach the device after
ownership flips are exactly the residual-write hazard that sovereignty
should eliminate --- drains must be real (\texttt{fsync} before
acknowledge) yet decoupled from failure detection, or a slow drain is
misread as initiator death. Third, the non-sovereign side's cached view has
no invalidation channel: the kernel page cache cannot learn that the GPU
overwrote the device, so staleness must be detected by a version gate on the
managed range, and residual staleness must be classifiable rather than
hand-waved.

CGIO answers these challenges with three orthogonal mechanisms. A
\emph{reservation write gate} enforces exclusivity at the device: the
receiving stack registers and acquires through raw capsules on its own I/O
queues, re-registers and preempts on conflict, and the target turns every
non-sovereign write into an explicit event. A \emph{five-phase handover}
drains in-flight buffered writes with fsync-before-acknowledge, serializes
concurrent handovers, and decouples heartbeats from draining so that a
frozen initiator is failed over in 2.5\,s while a slow drain is not. A
\emph{version gate} bumps a per-range epoch on every write and invalidates
the kernel page cache from two sources --- the epoch and the handover
sequence number --- with every residual stale read classified as benign,
racy, or a gate bug. Together they convert the three silent failure classes
into explicit, auditable protocol events.

\begin{figure}[t]
\centering
\includegraphics[width=\linewidth]{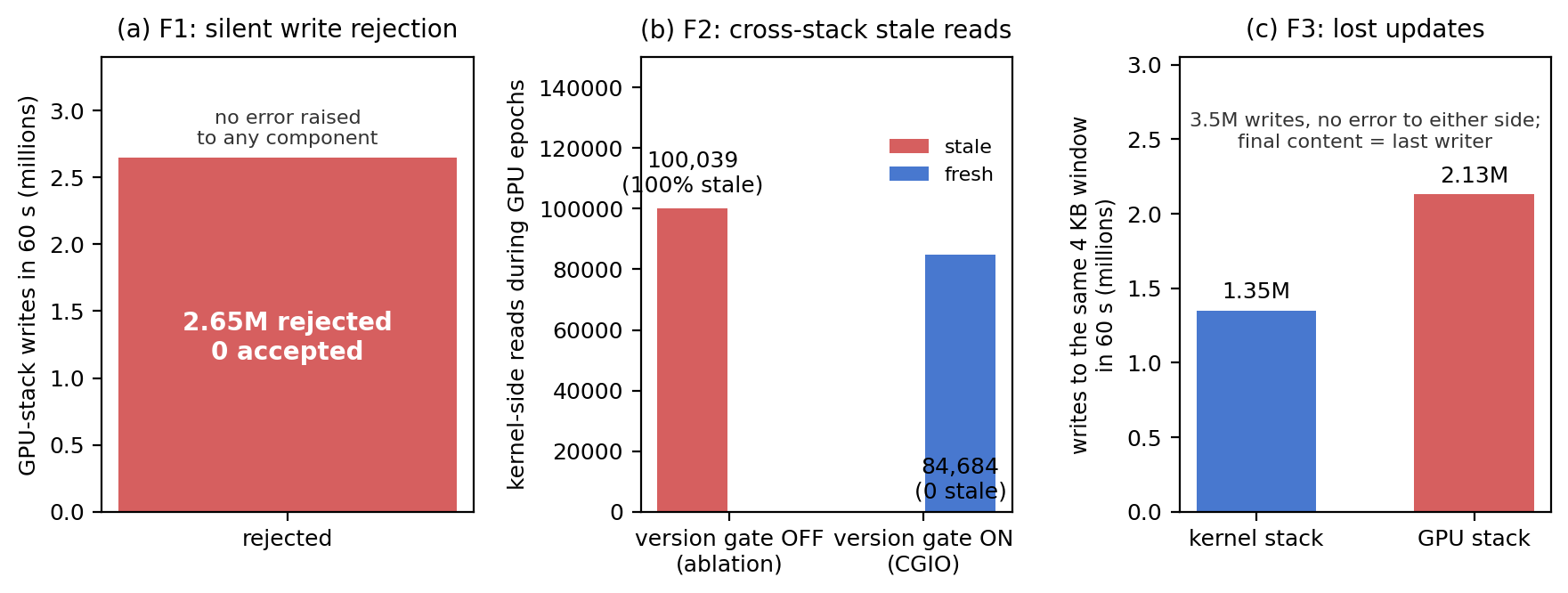}
\caption{Failure typology of the uncoordinated configuration:
(a) 2.65M silent write rejections in 60\,s; (b) 100\% stale page-cache
reads without the version gate vs.\ 0\% with it; (c) lost updates: both
stacks wrote the same 4\,KB window for 60\,s with no error to either
side; the final content is that of the last writer.}
\label{fig:typology}
\end{figure}

We summarize our contributions as follows.
\begin{itemize}[itemsep=2pt]
\item A problem formulation: CPU+GPU dual-sovereignty coexistence on one
NVMe namespace, with the first quantified failure typology for the
uncoordinated configuration (Fig.~\ref{fig:typology}, \S\ref{sec:typology}).
\item The CGIO design: reservation write gate, fsync-drain handover, and
dual-source version gate, each mapped to one failure class
(\S\ref{sec:design}).
\item A complete prototype requiring no target changes, no new NVMe
commands, and no fast-path checks (\S\ref{sec:impl}).
\item An evaluation on an NVMe-oF testbed: 275 sovereignty handovers with
zero failures at 0.88--1.44\,ms median; drains of at most 1.65\,ms;
front-end write latency of at most 57\,$\mu$s across switches on both
stacks; fail-slow takeover in 2.53\,s; and a host read application
sustaining 133K IOPS (218\,$\mu$s p99) while sovereignty alternates
(\S\ref{sec:eval}).
\end{itemize}

\section{Background and Failure Typology}\label{sec:typology}

\subsection{The two-initiator configuration}
Our testbed comprises an x86 host (the \emph{CPU initiator}) with an
NVIDIA L40S GPU (the \emph{GPU initiator}) and an NVMe-oF target exporting
one namespace of a 3.84\,TB NVMe SSD over RDMA. The CPU initiator uses the
kernel \texttt{nvme-rdma} transport: applications issue buffered writes
that land in the page cache and are flushed to the device by the kernel.
The GPU initiator (GNoF~\cite{gnof}) registers GPU memory with the NIC,
manages its own NVMe capsule submission over RDMA, and reads and writes the
device directly from GPU kernels --- no host CPU involvement, no page
cache. Both transports speak standard NVMe~\cite{nvmeof} to the same subsystem; the
target is stock SPDK with no CGIO-specific modifications.

The configuration is not exotic. Any GPU application built on
BaM-style~\cite{bam} or GNoF-style direct storage shares a device with the
host's own kernel stack as soon as the volume is also visible to Linux.

\subsection{Three silent failure classes}
We characterize the uncoordinated configuration with the two initiators
issuing 4\,KB writes to the same 4\,KB managed window, each stamping its
writes with a distinct tag (GPU: \texttt{0xB2B2} prefix; kernel:
\texttt{0xA1A2}).

\textbf{F1: Silent write rejection.} NVMe Write-Exclusive reservations are
honored by the target: once any initiator holds a WE reservation, writes
from the other initiator fail with reservation conflict. The failure is
\emph{silent} twice over: the GPU-side library surfaces it only as a status
code that a legacy application never checks, and the host side is
unaffected. In 60\,s of concurrent operation we measured 2.65M rejected
writes, unreported to any application.

\textbf{F2: Cross-stack stale reads.} The kernel page cache is not
invalidated when the GPU overwrites the device directly. While the GPU
initiator owns the window, 100\% of reads sampled from the kernel page
cache (100{,}039 samples over 120\,s) returned the kernel's own stale
contents rather than the device state.

\textbf{F3: Lost updates.} With both initiators writing the same window
concurrently and no reservation held, nothing stops either side: in a
60\,s run the kernel and GPU stacks completed 1.35M and 2.13M writes to
the same 4\,KB window with no error reported to either side, and the
window ended holding whichever side had written last. Whether the final
overwrite constitutes a lost update depends on whether the application
relies on read-modify-write over the shared window; either way, neither
stack is informed that its writes were discarded.

\textbf{F4 (amplifier): buffered-write latency masks the gate.} Even with a
gate, kernel buffered writes stalled in writeback throttling complete
seconds after ownership flips: in our pipeline runs, writes issued before a
flip continued to be \emph{counted} for $\sim$2.5\,s afterwards. A drain
that merely acknowledges quiesce without flushing the page cache is
therefore unsound.

\section{Design}\label{sec:design}

\begin{figure}[t]
\centering
\includegraphics[width=\linewidth]{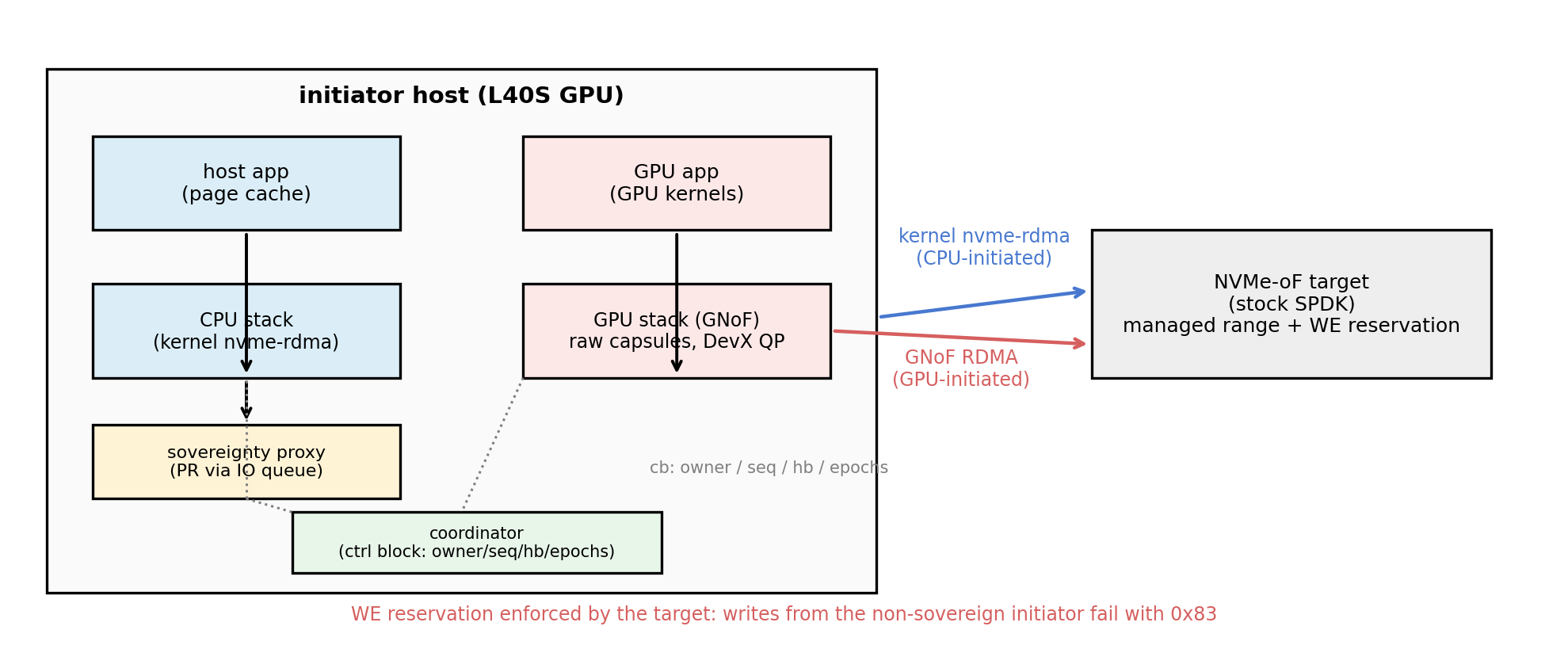}
\caption{CGIO architecture. Two full initiators --- the kernel stack
(host applications, page cache) and the GNoF GPU stack (GPU kernels, direct
RDMA capsules) --- share one NVMe namespace. A user-space coordinator owns
the control block (owner, sequence, heartbeats, version epochs); the target
enforces write sovereignty via its own WE reservation.}
\label{fig:arch}
\end{figure}

CGIO's goal: at any instant exactly one initiator holds \emph{write
sovereignty} for a managed range; sovereignty migrates at application-phase
granularity; non-sovereign access fails explicitly; fast paths carry no
checks. Three mechanisms, one per failure class:

\subsection{Reservation write gate (against F1, F3)}
Each stack registers with the target under a stable initiator identity and
acquires a WE reservation on the managed range when granted sovereignty;
the target rejects all other writes with reservation conflict. Because our
target whitelists reservation commands only on I/O queues, and preemption
removes the loser's registration, the acquiring side runs a closed loop:
\texttt{Register} $\rightarrow$ \texttt{Acquire}; on conflict,
re-\texttt{Register} then \texttt{PREEMPT} to take over. The CPU side
delegates this protocol to a sovereignty proxy holding the kernel-facing
identity; the GPU side issues raw reservation capsules through its own I/O
channel. On clean handovers the acquire is idempotent; after crashes, the
same loop re-takes the reservation without target modifications.

The gate applies to writes only. A Write Exclusive reservation blocks
writes from non-holders but does not block reads, so either stack may
read the namespace at any time, regardless of which side holds
sovereignty; reading never requires a handover.

\subsection{Five-phase fsync-drain handover (against F4)}
A coordinator drives each sovereignty migration through five phases:
(1)~quiesce: phase is set to \textsc{handover} and both stacks are asked to
drain; (2)~the old sovereign flushes its in-flight buffered writes with
\texttt{fsync} and only then acknowledges the drain --- an acknowledge
without flush is unsound (F4); (3)~the receiving side acquires the WE
reservation through the write gate, with the coordinator watching its
heartbeat so that a dead acquirer rolls back instead of wedging the
handover; (4)~the coordinator publishes the flip by incrementing the
handover sequence number and then the owner field, and bumps the managed
range's version epoch; (5)~resume. Two rules keep handovers correct:
concurrent handovers are serialized by a coordinator-side mutex (two
in-flight acquisitions otherwise interleave their flips), and failure
detection is independent of draining --- heartbeats use a value-change
method (any change in a bounded window proves liveness, independent of the
stack's time base), so a slow drain is never misread as death. If the
drain or acquire exceeds a deadline, the coordinator performs a
\emph{failover} that skips the drain and takes over directly.

\subsection{Dual-source version gate (against F2)}
Each managed range carries a version table entry whose epoch the writer
bumps after every write; the coordinator bumps it again at every handover
completion. The non-sovereign reader invalidates its page-cache view when
\emph{either} the epoch or the handover sequence number changes
(\texttt{posix\_fadvise(POSIX\_FADV\_DONTNEED)}), then re-reads. Freshness
is judged by writer prefix (the current holder's tag), not exact epoch
equality, because a continuously writing holder changes the epoch between
the invalidation and the read. Residual stale reads are classified after
the fact by re-reading the epoch: unchanged epochs mean the holder had not
yet produced its first write (benign), changed epochs mark the inherent
invalidation-to-read race, and any other case is a gate bug.

\section{Implementation}\label{sec:impl}
CGIO is $\sim$3.5K lines of C/CUDA in four user-space components:
(1)~a \emph{coordinator} owning the control block (a pinned, mlocked
shared-memory region with cache-line-separated fields) and the handover
state machine; (2)~the \emph{CPU stack}, a user-space process using the
kernel \texttt{nvme-rdma} transport for buffered writes and page-cache
reads; (3)~the \emph{GPU stack}, a GNoF-based process~\cite{gnof} whose GPU kernel
submits raw NVMe capsules (data and reservation) directly over RDMA and
whose host thread services control-block events; and (4)~a
\emph{sovereignty proxy} that performs the CPU side's PR protocol through
an SPDK I/O queue under the kernel stack's initiator identity. The GPU
stack reads the control block over PCIe through a mapped registration; all
GPU-side stores to host memory use \texttt{\_\_threadfence\_system()}.
The target is unmodified SPDK~\cite{spdk}; no new NVMe commands are introduced; the
data fast paths (kernel \texttt{pwrite}, GNoF submission) contain no
CGIO checks --- all gating is enforced by the device's own reservation
logic, and all version checks happen on the reader's slow path.

\textbf{Pluggable CPU transport.} The CPU-side transport is modular: in
addition to the kernel stack above, we implement an SPDK user-space CPU
stack variant in which the same sovereignty
protocol runs over an SPDK initiator connection --- the PR closed loop
issues raw reservation capsules on its own I/O queue (no separate proxy
process), sovereign writes go directly to the managed range from SPDK DMA
buffers, and drains reduce to draining outstanding queue pairs (no page
cache, hence no writeback drain). This variant serves SPDK-aware
deployments; \S\ref{sec:eval} reports both its transport-level
throughput and its behavior in the handover loop with the GPU stack.

\section{Evaluation}\label{sec:eval}
Our testbed: an x86 server (L40S, Linux 5.15, ConnectX-6) as initiator
host and a second server as SPDK target exporting one 3.84\,TB namespace
over RDMA at 100\,Gb/s InfiniBand. Unless noted, managed range = 4\,KB at
a fixed LBA; write tags as in \S\ref{sec:typology}.

\subsection{Handover latency and reliability}
We drove 275 consecutive handovers at a 2\,s cadence under continuous load
from both stacks: 275/275 succeeded, zero failures. Latency (quiesce
acknowledged through flipped ownership and resume, measured at the
coordinator): kernel$\rightarrow$GPU median 0.883\,ms, max 0.914\,ms;
GPU$\rightarrow$kernel median 1.436\,ms, p99 2.26\,ms, max 2.51\,ms
(the GPU$\rightarrow$kernel direction includes the proxy's preempt
path). The first handover after process start is a warmup outlier (7.6\,s)
dominated by first-touch registration; all steady-state samples lie under
2.6\,ms.

\begin{figure}[t]
\centering
\includegraphics[width=\linewidth]{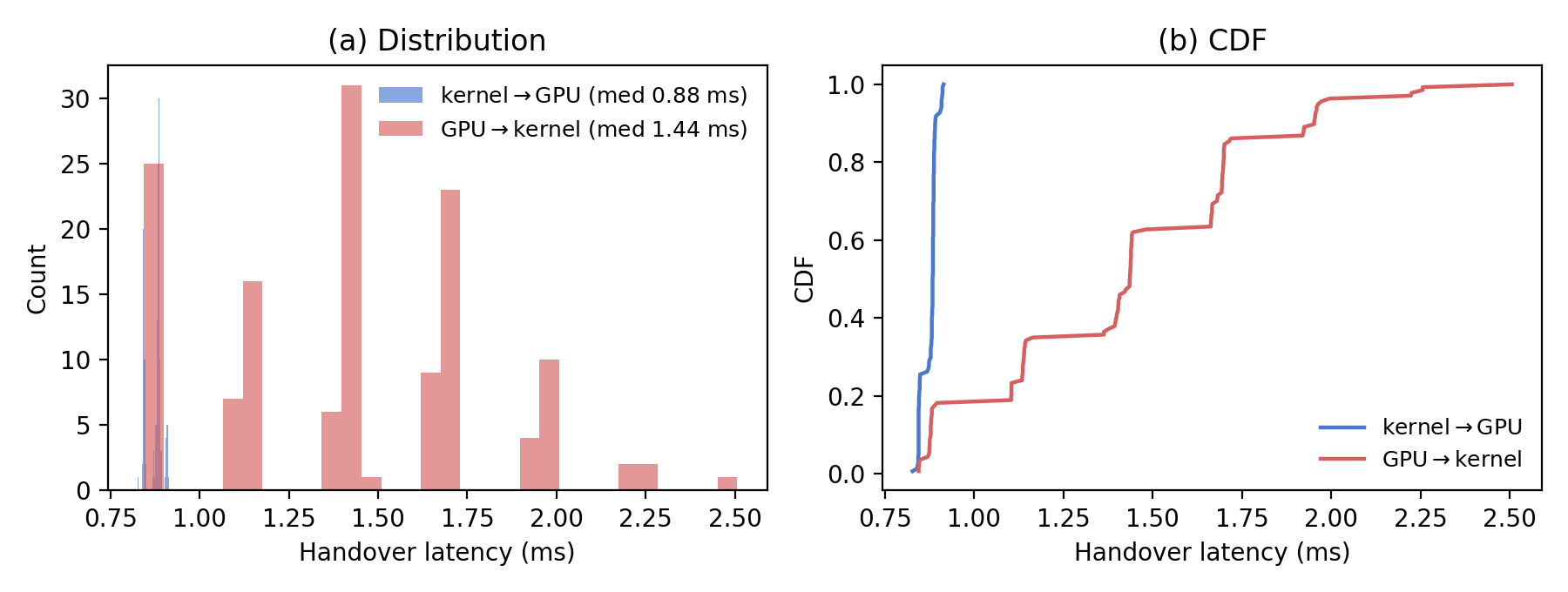}
\caption{Handover latency over 275 consecutive sovereignty switches
(excluding a single 7.6\,s first-touch warmup): (a) per-direction
distribution; (b) CDF. Zero failures.}
\label{fig:handover}
\end{figure}

\subsection{Drain cost}
Across 60 drains, the flush-before-acknowledge cost ranged 37\,$\mu$s to
1.65\,ms (median 718\,$\mu$s), bimodal: $\sim$41\,$\mu$s when no dirty
pages remained, $\sim$0.7--1\,ms when flushing an epoch's dirty pages.
Drain cost is thus bounded by the flush itself and negligible against the
handover budget.

\subsection{Front-end latency across switches}
Over a 300\,s alternating-sovereignty run: the CPU stack issued 114.5M
buffered writes, 99.9999\% completing in under 10\,$\mu$s with a maximum
of 30\,$\mu$s; the GPU stack issued 2.74M device writes, all under
100\,$\mu$s with a maximum of 57\,$\mu$s. Sovereignty switches are
invisible to front-end write latency on both stacks.

\subsection{Correctness under sovereignty}
With the version gate on, 84{,}684 reads during GPU epochs produced zero
stale reads with zero gate bugs; the failure typology's residual classes
(benign/racy) were 0 in this run and bounded at 0.09\% in a longer
configuration, all attributable to the flip-second bucket. With the gate
off (ablation), 100\% of 100{,}039 reads were stale. With drains
implemented as acknowledge-without-flush, writes stalled in writeback
continued for $\sim$2.5\,s after flips; with fsync-drain the acknowledgment
is sound. Under a fail-slow injection (SIGSTOP of the sovereign GPU stack),
the coordinator declared the initiator dead after 2\,s of heartbeat
silence and completed a skip-drain failover in 2.53\,s end to end, with
the CPU stack resuming 2M writes/s immediately.

\begin{figure}[t]
\centering
\includegraphics[width=\linewidth]{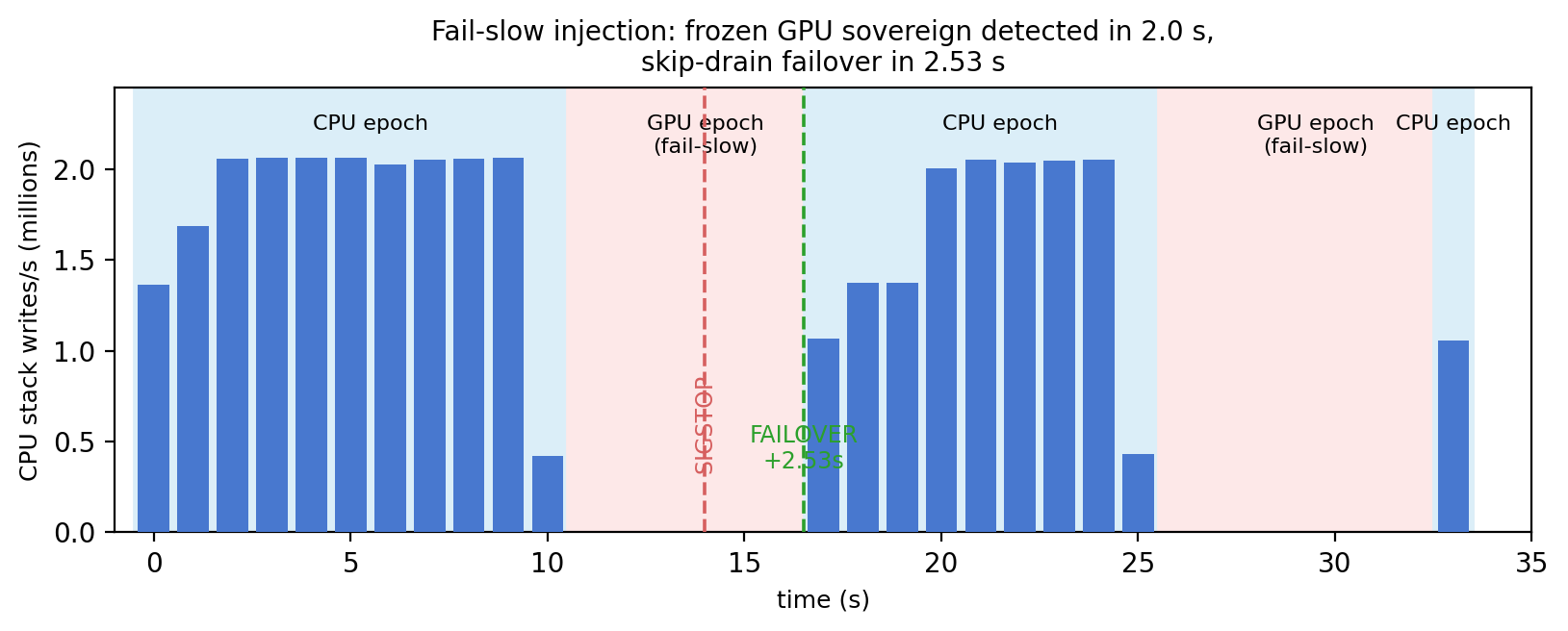}
\caption{Fail-slow injection: the sovereign GPU stack is frozen (SIGSTOP)
mid-epoch; heartbeats silence for 2.0\,s triggers skip-drain failover, and
the CPU stack resumes at 2M writes/s 2.53\,s after injection.}
\label{fig:failslow}
\end{figure}

\subsection{Coexistence with a host read application}
We ran a host read application (fio, 4\,KB \texttt{randread}, 2 jobs at
queue depth 8, on a disjoint device region) continuously while sovereignty
alternated 18 times between the two writers. The reader sustained 133K
IOPS (520\,MiB/s) with completion latency p50 = 106\,$\mu$s,
p99 = 218\,$\mu$s, p99.9 = 289\,$\mu$s: GPU-era device writes and host-era
buffered writes did not disturb the host application's read path, which
shares neither the managed window nor the reservation identity.

\begin{figure}[t]
\centering
\includegraphics[width=\linewidth]{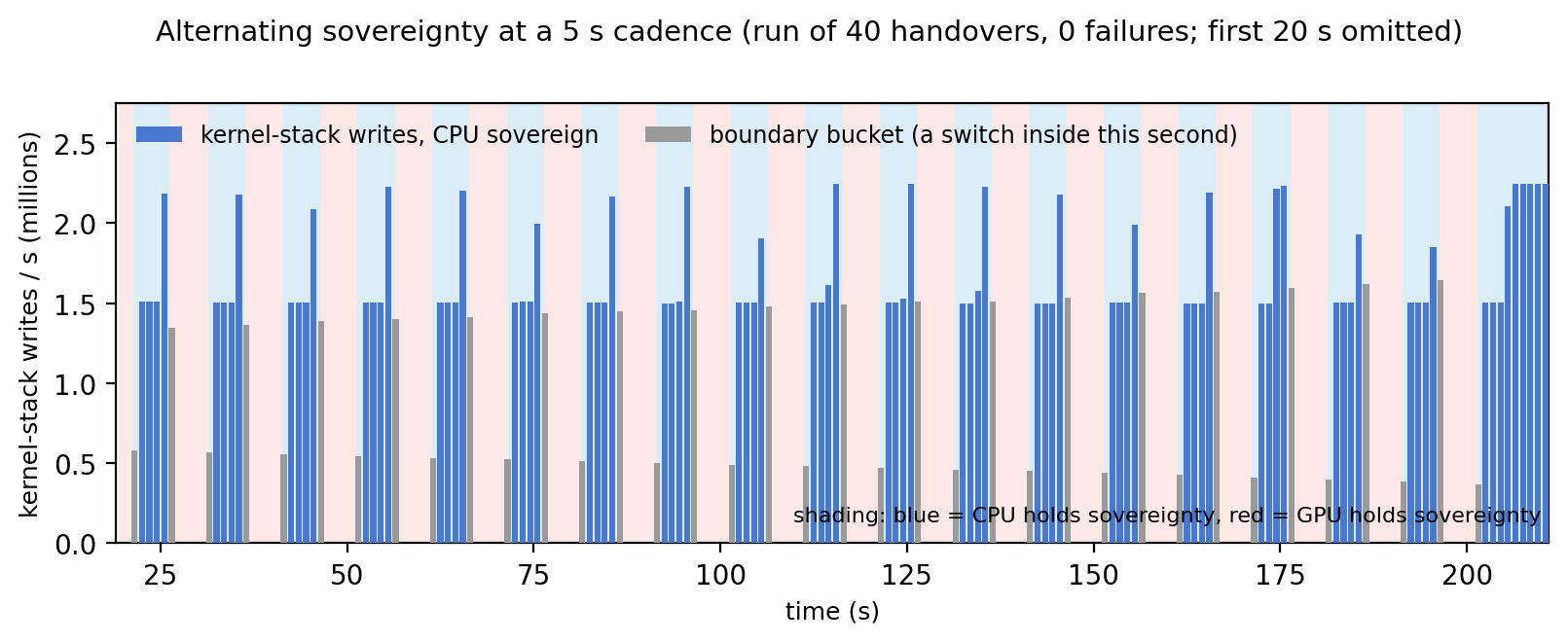}
\caption{Alternating sovereignty at a 5\,s cadence (one run of 40
handovers, zero failures; the first 20\,s are omitted): per-second writes
of the kernel stack, shaded by the side holding sovereignty. Gray bars are
boundary seconds in which a switch occurred. The kernel stack wrote in
every whole second of CPU sovereignty (100 of 100) and in none of GPU
sovereignty (0 of 73).}
\label{fig:pipeline}
\end{figure}

\subsection{Phase-alternating workload A/B}
The coexistence results above characterize isolation; this experiment
quantifies the \emph{benefit} of switching. We compose a three-phase
workload --- 4\,KB sequential write (30\,s), large-block sequential write
(30\,s), 4\,KB sequential read (30\,s) --- and execute it three times,
moving all bytes through one fixed path per run: kernel-only, GNoF-only,
and CGIO with per-phase sovereignty (each phase physically executed by its
winning path). Total bytes in 90\,s: kernel-only 184{,}440\,MiB;
GNoF-only 177{,}591\,MiB; CGIO 206{,}696\,MiB --- \textbf{+12.1\% over
kernel-only and +16.4\% over GNoF-only}. No single path wins every phase
(the kernel wins the 4\,KB phases at 1801 vs.\ 914\,MiB/s and 646 vs.\
562\,MiB/s; the GPU path wins large-block writes at 4443 vs.\ 3701\,MiB/s),
so a fixed choice always forfeits one phase. The gain is bounded by the
phase structure of the workload and the six handovers it costs ($<$10\,ms
total); GPU-sovereign phases additionally consume zero host CPU.

\subsection{Checkpoint: GPU-direct vs.\ host-mediated}\label{sec:eval-checkpoint}
The canonical GPU-sovereignty phase is checkpointing: gigabytes of model
state resident in GPU memory must reach storage. We compare the two paths
on a 1\,GB checkpoint (128\,MB chunks, direct I/O, repeated 3$\times$).
\emph{GPU-direct} (GNoF, 128\,KB capsules): 4332\,MiB/s sustained, zero
host CPU, no staging memory. \emph{Host-mediated} (cudaMemcpy to pinned
host memory, then O\_DIRECT \texttt{pwrite}): 3830$\pm$15\,MiB/s,
$\approx$1 host core busy, 128\,MB pinned staging buffer, and a
double PCIe traversal; its bottleneck is the device-to-host memcpy
($\approx$3.2\,GB/s). GPU-direct is +13\% on rate and eliminates the host
from the checkpoint path entirely --- and has headroom (the fabric itself
carries 23.5\,GB/s at 64\,KB I/O~\cite{gnstor}), whereas the host path is
pinned at the memcpy ceiling.

\textbf{End-to-end, in a live training run.} The synthetic rates carry
over to the real application unchanged. We instrument the GPT-2 124M run
to checkpoint 1.03\,GB (model + AdamW state, flattened to one GPU buffer)
on alternating saves through both paths. Host-mediated
(\texttt{torch.save}): 1845--1922\,ms per checkpoint, of which
$\approx$1.75\,s is the host serializing tensors --- a full training
iteration is stalled and one core is pinned at 93\%.
GPU-direct: the training process exports the buffer through a CUDA IPC
handle to a small resident writer process (which owns the GNoF session),
and the write proceeds entirely on the GPU: 233--254\,ms per checkpoint
(4387\,MiB/s, matching the synthetic 4332\,MiB/s) with 10--15\,ms of
host CPU in total --- 7.8$\times$ faster wall-clock, and the host drops
from 93\% of a core to under 1\%. We verified correctness independently
of the GPU path by reading the written region back through a separate
kernel NVMe-oF connection: the on-device bytes match the source buffer
(md5). The training process never touches the storage stack at all.

\subsection{Two-path characterization}
Per-phase single-path throughput on the same access pattern: 4\,KB
sequential read --- kernel 684 vs.\ GPU 551\,MiB/s; 4\,KB sequential
write --- 1784 vs.\ 909\,MiB/s; large-block sequential write --- kernel
3766 vs.\ GPU 4553\,MiB/s (GPU issuing 128\,KB commands; see below). The
CPU path dominates interactive 4\,KB phases; the GPU path dominates
large-block rewrite phases and, critically, consumes zero host CPU
(the kernel path burns $\sim$2.5 cores at 453K IOPS while the GPU path
runs at 0\%). This asymmetry is what phase-granularity sovereignty
monetizes.

\textbf{SPDK CPU transport.} Because the CPU-side transport is pluggable,
we additionally measure the same device through a stock SPDK user-space
initiator (RDMA to the same target, 2 cores): 4\,KB random write reaches
1{,}043K IOPS (4{,}077 MiB/s), 4\,KB random read 1{,}475K IOPS
(5{,}765 MiB/s), and 1\,MB writes 4{,}497 MiB/s. On a single core each
(4\,KB random reads at queue depth 64), the SPDK initiator reaches 1.05M
IOPS on 1.00 core of whole-machine CPU, whereas the kernel path's best
run reaches 337K IOPS (the kernel path used 1.0--1.4 cores across runs).
These are figures for the two transports themselves, obtained with stock
tools (fio and SPDK's own performance tool) rather than our stack; the
next experiment exercises our SPDK stack.

\textbf{SPDK CPU stack in the handover loop.} We then replaced the kernel
stack and its proxy with the SPDK CPU stack and repeated the
alternating-sovereignty experiment against the same GPU stack (3\,s
cadence, 150 handovers, both stacks writing the managed range during
their own epochs). All 150 handovers succeeded, with no drain timeouts in
steady state. The first handover begins before the GPU stack has
connected and is the only cold one; over the remaining 149, latency is
CPU-stack$\rightarrow$GPU median 875\,$\mu$s (max 1.16\,ms) and
GPU$\rightarrow$CPU-stack median 1.69\,ms (max 1.72\,ms). During its epochs
the SPDK stack completed 1.02M writes, none rejected by the target;
across GPU epochs its 465{,}457 reads of the managed range all returned
GPU-written data; and the GPU stack completed 6.1M writes, none rejected.
Checking the SPDK stack's own per-second log against ownership: in all
151 whole seconds in which it observed CPU sovereignty it issued writes,
and in all 151 whole seconds of GPU sovereignty it issued none (the 149
boundary seconds that span a switch are excluded). The handover protocol,
write gate, and drains therefore run unchanged on the second CPU
transport.

\begin{figure}[t]
\centering
\includegraphics[width=\linewidth]{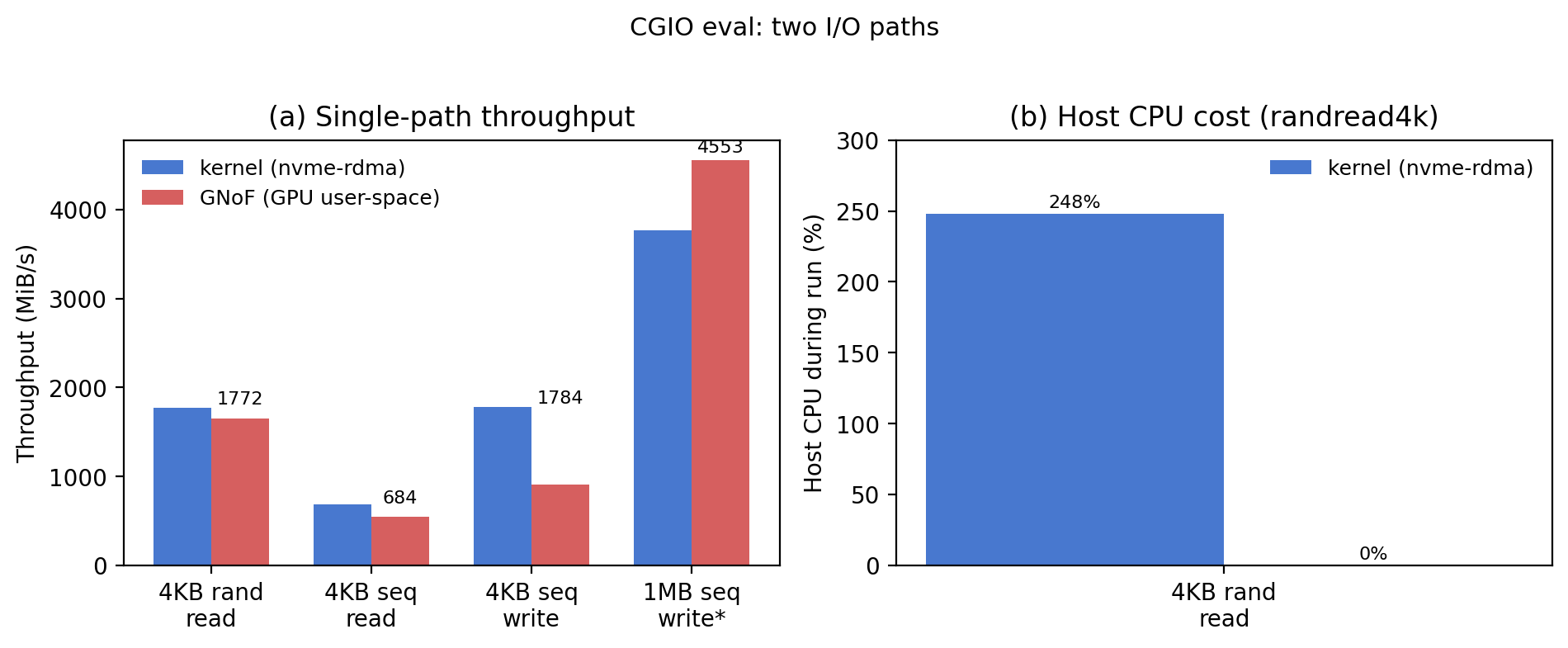}
\caption{(a) Single-path throughput per phase; (b) host CPU consumed by
the kernel path vs.\ zero for the GPU path (4\,KB randread). *The GPU bar
for 1\,MB writes aggregates 128\,KB commands (GNoF issues no single
command larger than the target MDTS).}
\label{fig:paths}
\end{figure}

\subsection{Limitations}
(i) Our GNoF data path does not split I/O larger than the target's MDTS
(128\,KB); oversized commands time out rather than fail fast, so large
blocks must be issued as $\le$128\,KB commands until initiator-side
splitting is implemented. (ii) Rapid target restarts require spacing
(DPDK huge-page/env initialization contention); all scripted experiments
use graceful termination. (iii) Our prototype covers one GPU, one
namespace, and one managed range per namespace; the control block's
version table (64 entries) and owner enumeration are the extension points.
(iv) We evaluate with a synthetic LSM-style phase workload because no
RocksDB build was available in our offline environment; the phase driver
and its interface are released for reproduction with real applications.

(v) The CPU-side transport is pluggable; our main evaluation uses the
kernel stack (required for unmodified POSIX applications, whose
page-cache semantics create the coherence problems CGIO solves), and we
report results for the SPDK CPU stack as well. For SPDK-aware
deployments --- datasets exceeding memory, custom data loaders --- the
SPDK CPU stack runs the same protocol without POSIX semantics; in that
shape the page-cache coherence and writeback-drain problems disappear,
and sovereignty reduces to classical mutual exclusion. CGIO deliberately
targets the harder, kernel-boundary shape because it is the one real
deployments cannot partition away.

\section{Related Work}\label{sec:related}
\textbf{GPU-initiated storage.} BaM~\cite{bam} puts NVMe queues in the GPU;
GPUfs~\cite{gpufs} provides a GPU-side file system; GNStor~\cite{gnstor} and its user-space engine~\cite{ufa} drive
remote flash from GPU memory over RDMA; our companion system
GNoF~\cite{gnof} lets GPU threads drive standard, unmodified NVMe-oF
targets directly; GoFS~\cite{gofs} scales direct
storage accesses behind a GPU-orchestrated file system;
CAM~\cite{cam} manages GPU-initiated I/O asynchronously from the CPU;
Umap~\cite{umap} revisits memory-mapped I/O for distributed file systems. AGILE~\cite{agile} integrates
GPUDirect Storage asynchronously; recent I/O-stack work re-examines the
GPUDirect path itself~\cite{gdsrefactor,gdsquant}.
All are one-directional or fixed-division: the host application is either
out of the loop once the GPU owns the volume or relegated to a permanent
management role. CGIO
keeps both initiators as full peers; its GPU stack builds on our companion
system GNoF~\cite{gnof}, which gives GPU threads a data plane against
unmodified NVMe-oF targets, and CGIO adds the cross-stack sovereignty
semantics that GNoF does not define. \textbf{Control/submit separation.}
CoPilotIO~\cite{copilotio} splits control from submission --- the CPU
administers the controller and services completions while GPU threads
submit I/O --- but the division of labor is fixed: the CPU is always the
control and completion plane, there is no sovereignty migration, and the
two sides write disjoint regions. CGIO instead provides transferable write
sovereignty with an explicit conflict protocol.
\textbf{Host-mediated staging.} NVIDIA GPUDirect Storage~\cite{gds}
removes the CPU bounce buffer for bulk transfers but the host still
initiates and mediates every transfer; per-request GPU-side routing would
additionally require checks on the data fast path and cannot express
application-phase ownership. \textbf{Multipath NVMe}
(nvme-rdma multipath) serializes paths inside the kernel and excludes the
GPU. \textbf{Multi-host NVMe sharing.} pNFS SCSI layouts arbitrate client access
to shared NVMe storage through reservations~\cite{pnfs}; Markussen et al.
share a single-function NVMe device across a PCIe cluster~\cite{markussen};
Resd builds an RDMA control plane for NVMe shared-disk clusters~\cite{resd};
lazy cache coherence has been explored for immutable
data~\cite{nvmeoflazy}. These systems coordinate kernel clients across
nodes; CGIO coordinates a kernel stack and a GPU user-space stack within
one node, where the GPU side cannot participate in kernel-resident
protocols. \textbf{Distributed mutual exclusion} --- leases~\cite{leases},
fenced tokens, and graceful handover~\cite{chubby} --- is standard in
cluster systems; CGIO transplants these primitives into NVMe namespace
management, with the device's own reservation logic as the enforcement
point and the page cache as the coherence client.

\section{Conclusion}\label{sec:conclusion}
Dual-sovereignty coexistence turns the accidental cohabitation of kernel
and GPU I/O stacks on one namespace into a defined semantics: one writer,
explicit failures, migratable authority, and clean fast paths. Three
mechanisms --- device-level reservation gating, real (fsync) drains on a
five-phase handover, and a dual-source version gate --- eliminate the three
silent failure classes of the uncoordinated configuration at a switching
cost under 2.5\,ms and with front-end latency in the tens of microseconds.
Beyond the single-GPU prototype, per-namespace version tables and
initiator-side MDTS splitting are the natural next steps.

\end{document}